\documentclass[]{IEEEtran}
\usepackage{amsmath,amssymb,amsthm}
\usepackage{booktabs,array}
\usepackage{graphicx}
\usepackage{stfloats}
\usepackage{balance}
\usepackage{cite}
\usepackage[hidelinks]{hyperref}


\newtheorem{theorem}{Theorem}

\newtheorem{proposition}{Proposition}
\newtheorem{corollary}{Corollary}
\theoremstyle{definition}
\newtheorem{assumption}{Assumption}
\newtheorem{definition}{Definition}
\theoremstyle{remark}

\newcommand{\Ttil}{\widetilde{\mathbb{T}}^2}
\newcommand{\Tst}{\mathbb{T}^2}
\newcommand{\lat}{\ell_u}
\newcommand{\Sset}{\mathcal{S}}
\newcommand{\Xs}{X_\star}
\newcommand{\dd}{\,\mathrm{d}}
\newcommand{\R}{\mathbb{R}}
\newcommand{\Z}{\mathbb{Z}}
\newcommand{\Q}{\mathbb{Q}}
\newcommand{\E}{\mathbb{E}}
\newcommand{\Prob}{\mathbb{P}}
\newcommand{\kvec}{\mathsf{k}}

\title{The Handover Process of Walker Satellite Networks: Intensity, Sojourn Times, and Effective Payload Rate}
\author{Chang-Sik Choi,~\emph{Member,~IEEE}\thanks{This work was funded partly by NRF RS-2024-00334240 and BK21 FOUR(Connected AI Education \& Research Program for Industry and Society Innovation, KAIST EE, No. 4120200113769).}\thanks{Chang-Sik Choi is with the School of Electrical Engineering, KAIST,
South Korea (email: changsik@kaist.ac.kr).}}

\begin{document}
\maketitle

\begin{abstract}
Broadband low Earth orbit (LEO) networks must maintain service while orbital motion repeatedly changes the serving satellite of a stationary user. Constellation design therefore affects not only coverage and downlink rate but also handover frequency and interruption loss. We develop a stochastic-geometric framework for nearest-satellite handovers in Walker constellations with zero inter-plane phasing. We retain the deterministic orbital motion as a linear flow in a two-dimensional phase space. Each handover is then a boundary crossing between states with different serving satellites. This representation yields exact finite-constellation formulas for handover intensity, orbit-aware handover class probabilities, and the distribution of time between handovers. For irrational angular-speed ratios, we derive the long-term effective payload rate under fixed handover interruptions. The result retains the dependence between link quality and the elapsed time since the latest handover. A high-density approximation separates the overall growth of handover intensity from geometric oscillations across integer constellation designs. It also yields bounded, non-exponential sojourn-time distributions. Spherical-orbit simulations validate the analytical results. Constellations with comparable satellite populations exhibit different handover compositions and effective payload rates when their orbital allocations differ. A two-constellation experiment further shows how association and interference couple the performance of overlapping networks. These results connect constellation geometry to the frequency of control procedures, service continuity, and delivered rate. They provide a basis for accounting for handover performance at the constellation-design stage.
\end{abstract}

\section{Introduction}\label{sec:intro}

\subsection{Motivation}

\IEEEPARstart{L}{ow} Earth orbit (LEO) communication systems are evolving from narrowband satellite services into broadband access networks that carry persistent, high-rate sessions \cite{Kod21,TR38821}. A satellite at an altitude of a few hundred kilometers completes one orbit in approximately ninety minutes. A stationary ground terminal can therefore change its serving satellite repeatedly during one session. This network-induced mobility distinguishes a LEO access network from a terrestrial cellular network. Each serving-satellite change can require measurements, target selection, context transfer, random access, and resource reconfiguration. Its execution can interrupt packet delivery and increase latency. The handover intensity determines how often the network incurs these control-plane and user-plane costs. The sojourn-time distribution determines the time available to prepare the next handover. The residual sojourn time determines whether a scheduling decision can be completed before the serving link changes. Moreover, link quality and the time elapsed since the latest handover depend on the same constellation state. Their dependence must therefore be retained when evaluating the delivered payload rate. Current non-terrestrial network (NTN) specifications permit conditional handovers with time-based and location-based triggers in addition to measurement-based triggers \cite{TS38300}. These mechanisms require a quantitative understanding of when handovers occur. A target-selection rule alone does not provide this timing information.

Constellation densification for reliable broadband service sharpens this problem. More satellites can improve availability and shorten the serving distance. They can also enable greater spatial reuse. At the same time, densification creates more competing serving regions and can shorten the interval over which one satellite remains preferable. Handover statistics are therefore coupled to the same constellation parameters that control coverage and rate. Walker constellations provide the appropriate geometry for analyzing this coupling. A Walker pattern is a deterministic arrangement of circular orbital planes and regularly spaced satellite slots \cite{Wal84}. This architecture captures the first-order geometry of several operational and proposed commercial LEO constellations \cite{Kod21,Voi24}. The plane spacing and the relative phase of the satellite slots determine the order and the exact epochs at which the nearest satellite changes. We focus on zero inter-plane phasing because this important Walker design preserves a regular plane--slot geometry without introducing additional plane-wise phase parameters. Relative to the rotating Earth, the constellation motion admits a linear-flow representation on a two-dimensional torus \cite{ChoTVT26,ChoBac26}. Each user-level metric is a deterministic function of this flow and is therefore a factor of the dynamical system.

Spatial stochastic-geometry models have produced tractable coverage probabilities and rate expressions for satellite networks by representing a constellation as a spatial point process \cite{SKM13,Oka20,Tal21,AlH21,ChoTCOM25}. These results characterize typical network performance for a given time. A handover, however, is a level crossing of a temporally coupled association process. Independent snapshots do not retain the trajectory that determines the handover epoch and the subsequent sojourn time. To analyze the handover process, we retain the exact motion of the Walker constellation through a dynamical-system representation. The state-torus representation turns handover epochs into crossings of the nearest-satellite tie set, where two or more satellites attain the minimum distance. Stochastic-geometric flux and event-conditioned (Palm) probabilities then characterize the resulting handover point process. This event-based analysis jointly quantifies the control frequency, the available service time, and the payload rate after handover interruptions.

\subsection{Related Work}

Handover research in LEO systems predates the current mega-constellation era. Early work studied satellite-fixed spot beams, channel reservation, handover queuing, and admission control for mobile-satellite telephony. These studies established that handover failures consume capacity and can terminate an ongoing call. They also derived traffic-level blocking and dropping probabilities under specific channel-allocation policies \cite{Mar98,DRF95,Chow06}. Handover arrivals entered these models through holding-time and visibility-time distributions at the traffic level. They did not enter as an exact event process of the constellation. The models were designed for legacy constellations and circuit-oriented traffic. They do not characterize the handover point process generated by a modern Walker constellation or its dependence on constellation densification.

The emergence of broadband LEO constellations has shifted the focus from call admission to association, resource allocation, and protocol execution. Graph and network-flow formulations select sequences of serving satellites under load, link-quality, or handover-cost constraints \cite{Zhang21,Hoz22}. Beamforming and cooperative transmission have been used to trade spectral efficiency against handover frequency in ultra-dense systems \cite{Zhou23}. Handover-aware optimization explicitly targets service continuity \cite{Wang23}. Recent simulation studies compare closest-satellite, maximum-visibility, and link-quality-based strategies on emerging non-geostationary-orbit constellations \cite{Voi24}. Standards-aligned evaluations quantify measurement-based and conditional handover procedures in NTN scenarios \cite{Juan22}. Learning-based protocols exploit predictable orbital motion to reduce access delay, signaling, or unsuccessful handovers \cite{Lee24,He26}. This line of work demonstrates the importance of handover as satellite networks become denser and carry higher-rate traffic. These studies primarily ask how to execute a handover or select its target. Our focus is instead the event process induced by the constellation geometry under a fixed association rule.

A separate line of work develops spatial stochastic-geometry models for satellite networks. Binomial and Poisson point processes on the sphere have been used to analyze coverage probabilities and rates \cite{Oka20,Tal21,AlH21}. Cox point processes represent orbital organization by generating random orbits and placing satellites on those orbits. These models have been used to analyze multi-altitude networks, coverage footprints, and delay-tolerant architectures \cite{ChoTCOM25,ChoTVT24,ChoJSAC24}. Their motion invariance supports the characterization of network performance at a typical time. Such typical-time results alone do not specify the trajectory through successive serving regions. Analytical temporal results also exist. Al-Hourani derives pass-duration statistics \cite{AlHPass21} and studies session durations between handovers under two handover mechanisms \cite{AlHSession21}. These studies establish an analytical basis for handover timing. The question here is how to retain the fixed orbital membership and deterministic motion of a finite Walker constellation when characterizing its handover events.

In this context, the Walker point process introduced in \cite{ChoTVT26} and extended in \cite{ChoBac26} provides a natural setting in which this joint spatial and temporal structure can be retained. In a Walker point process, the orbital planes and satellite slots evolve according to angular phase variables that are deterministic functions of time. The entire time-varying constellation can therefore be represented by a low-dimensional state. Previous work showed that this state evolves as a linear flow on a torus and used ergodic theory to express time averages of distance, coverage, and downlink rate \cite{ChoTVT26,ChoBac26}. The underlying ergodic results are given in \cite{Wal82,KH95,CFS82}. For a user at a fixed latitude, nearest-satellite association maps each labeled torus state to its serving satellite. The serving-satellite process is therefore a \emph{factor} of the same dynamical system. Handover events are the state-space boundary crossings at which this factor changes. Our contribution is an exact finite-constellation characterization of these crossings, their orbit-aware Palm marks, and their coupling to payload delivery. More broadly, this analysis provides a starting point for characterizing handovers in planned networks whose spatial configurations evolve deterministically over time.

\subsection{Contributions}

\begin{itemize}
\item \textbf{Exact finite-constellation handover process.} Starting from the Walker flow with uniformly distributed initial phases in \cite{ChoTVT26,ChoBac26}, we represent handover epochs as crossings of the nearest-satellite tie set. The resulting handover process is stationary for every angular-speed ratio and ergodic for an irrational ratio. A boundary-flux integral gives the exact handover intensity of a finite constellation. The same geometry gives the orbit-aware handover class probabilities and a chord representation of the sojourn-time distribution observed at handovers.
\item \textbf{Handover-aware effective payload rate.} For an irrational angular-speed ratio, we derive the long-term payload rate when each handover causes a fixed interruption. The result averages the state-dependent conditional downlink rate only after this interruption has elapsed. It therefore preserves the dependence between link quality and the elapsed time since the most recent handover. We also give a one-dimensional integral for the conditional downlink rate under Rayleigh fading.
\item \textbf{High-density handover geometry.} Let $N$ be the number of orbital planes and $M$ the number of satellites per plane. Under joint densification with $M\to\infty$ and $N/M\to\gamma\in(0,\infty)$, we approximate the serving-cell geometry by the Voronoi tessellation of a lattice with a design-dependent two-point basis. This yields
\begin{equation*}
\lambda_H=\frac{K_{M,N}}{2\pi}\sqrt{(Mv_\omega)^2+(Nv_\theta)^2}[1+o(1)],
\end{equation*}
where $v_\omega$ is the in-plane orbital-phase rate and $v_\theta$ is the Earth-fixed node-longitude drift rate. The dimensionless factor $K_{M,N}$ captures the projected Voronoi-edge geometry relative to the state-flow direction. It does not grow with $M$ or $N$ under the stated high-density conditions. The same geometry gives sojourn-time distributions for evaluating handover preparation, scheduling, and service availability.
\item \textbf{Numerical validation and communication implications.} We validate the exact finite-constellation intensity, its high-density approximation, the sojourn-time distribution, and the effective payload rate with spherical-orbit simulations. We show how orbital allocation changes handover composition and effective payload rate at comparable satellite populations. We separate the rate variation caused by link and interference geometry from the additional loss caused by handover interruptions. A controlled two-constellation experiment examines how association and interference couple the performance of overlapping networks.
\end{itemize}

\section{System Model}\label{sec:model}

\subsection{Earth Geometry}

The Earth is a ball of radius $r_e$ centered at the origin. The user $u$ is a fixed point on the surface of the Earth at latitude $\lat$. We place the user at longitude zero in the Earth-fixed frame. This choice loses no generality because the longitude of the user is absorbed into the initial node longitude $\theta_0$ defined below. Therefore $u = r_e(\cos\lat,\, 0,\, \sin\lat).$ All satellites move on the sphere of radius $r_s > r_e$. The altitude of the constellation is $r_s - r_e$.

\subsection{Walker Constellation with Zero Inter-Plane Phasing}

The constellation consists of $N\geq2$ orbital planes. Every plane has inclination $\varphi$. The ascending-node longitude of plane $i$ in the Earth-fixed frame is $\theta(t) + 2\pi i/N$ for $i = 0,\ldots,N-1$. Every plane carries $M\geq2$ satellites. The in-plane phase of slot $j$, measured along the orbit from the ascending node, is $\omega(t) + 2\pi j/M$ for $j = 0,\ldots,M-1$. The phase $\omega(t)$ is common to all planes. Thus, the inter-plane phasing factor in the Walker delta notation equals zero \cite{Wal84}. Adding the same constant phase to every orbital plane only replaces $\omega_0$ by a shifted initial state in \eqref{eq:dynamics}. It does not create relative inter-plane phasing. Only differences among plane-wise phase offsets can change the constellation geometry. Such offsets are outside the zero-phasing model studied here.

We collect the direction of a satellite into a single map. For a node longitude $\theta$ and an in-plane phase $\omega$, the unit position vector is
\begin{equation}\label{eq:s}
s(\theta,\omega) = \begin{pmatrix} \cos\theta\cos\omega - \sin\theta\cos\varphi\sin\omega \\ \sin\theta\cos\omega + \cos\theta\cos\varphi\sin\omega \\ \sin\varphi\sin\omega \end{pmatrix}.
\end{equation}
The position of satellite $(i,j)$ at time $t$ is
\begin{equation}
x_{ij}(t) = r_s\, s\!\left(\theta(t) + \tfrac{2\pi i}{N},\; \omega(t) + \tfrac{2\pi j}{M}\right).
\end{equation}
The dynamics of the two angles are linear:
\begin{equation}\label{eq:dynamics}
\theta(t) = \theta_0 - v_\theta t, \qquad \omega(t) = \omega_0 + v_\omega t.
\end{equation}
Here $v_\omega$ is the orbital angular speed of the satellites. The rate $v_\theta$ is the drift rate of the node longitude in the Earth-fixed frame. The rotation of the Earth is the main contribution to $v_\theta$. The definition of $v_\theta$ can also include nodal precession caused by the oblateness of the Earth. This extension does not change the structure of the model.

The distance from the user to satellite $(i,j)$ is $d_{ij}(t) = \lVert x_{ij}(t) - u\rVert$. We define the central-angle cosine
\begin{align}\label{eq:g}
g(\theta,\omega) &= \left\langle s(\theta,\omega),\, \frac{u}{r_e}\right\rangle \nonumber\\
&= \cos\lat\big(\cos\theta\cos\omega - \sin\theta\cos\varphi\sin\omega\big) \nonumber\\
&\quad + \sin\lat\,\sin\varphi\sin\omega.
\end{align}
By the law of cosines,
\begin{equation}\label{eq:lawcos}
d_{ij}(t)^2 = r_s^2 + r_e^2 - 2 r_s r_e\, g\!\left(\theta(t) + \tfrac{2\pi i}{N},\; \omega(t) + \tfrac{2\pi j}{M}\right).
\end{equation}
Therefore every distance in the constellation is a lattice translate of one function. This observation drives the reduction below.

\subsection{The Two Tori and Linear Flow}

The map $s$ in \eqref{eq:s} is $2\pi$-periodic in each argument. We therefore regard $z = (\theta,\omega)$ as a point of the \emph{full torus} $\Ttil = (\R/2\pi\Z)^2$ where $/$ denotes the quotient operation. The full torus is the coordinate space of a single satellite.

The $NM$ satellite offsets form the finite set
\begin{equation}\label{eq:offsetset}
\mathcal H_{N,M}=\left\{h_{ij}=\left(\frac{2\pi i}{N},\frac{2\pi j}{M}\right):
0\leq i<N,\ 0\leq j<M\right\}.
\end{equation}
The constellation at state $z$ is the set of translates $\{z+h:h\in\mathcal H_{N,M}\}$ on the full torus. Translating $z$ by any element of the lattice
\begin{equation}
\Lambda = \dfrac{2\pi}{N}\Z \times \dfrac{2\pi}{M}\Z
\end{equation}
only permutes these $NM$ points. Consequently, the unlabeled constellation has the \emph{state torus}
\[
\Tst = \R^2/\Lambda.
\]

By \eqref{eq:dynamics}, the state evolves as the linear flow on $\Tst$
\begin{equation}\label{eq:flow}
z(t) = z_0 + t v \pmod{\Lambda}, \qquad v = (-v_\theta,\, v_\omega),
\end{equation}
with $z_0$ being the initial condition.

\subsection{The Point Process and Its Factor}

The Walker point process is the point process on the sphere $r_s\mathbb{S}^2$ given by
\begin{equation}
\Psi(t) = \sum_{i=0}^{N-1}\sum_{j=0}^{M-1} \delta_{x_{ij}(t)}.
\end{equation}
Here $\delta_x$ denotes a unit point mass at $x$. The configuration map $z \mapsto \Psi[z]$ makes $\Psi(t) = \Psi[z(t)]$ a deterministic function of the state. The nearest-satellite distance process is
\begin{align}\label{eq:Xstar}
\Xs(t) &= \min_{i,j} d_{ij}(t) = f(z(t)), \\
f(z) &= \min_{h \in \mathcal H_{N,M}} \sqrt{r_s^2 + r_e^2 - 2 r_s r_e\, g(z + h)}.
\end{align}
The minimum in \eqref{eq:Xstar} runs over the $NM$ physical satellite offsets. A translation by $\Lambda$ permutes the terms in this minimum. Therefore, $f$ is well defined on $\Tst$.

\begin{assumption}[Visibility]\label{as:A1}
We assume $|\lat| < \varphi$ and
\begin{equation}\label{eq:visibilitycondition}
\sup_{z \in \Tst} f(z) \le \sqrt{r_s^2 - r_e^2}.
\end{equation}
\end{assumption}

The threshold $d_{\rm hor}=\sqrt{r_s^2-r_e^2}$ is the distance at which the line of sight from the user is tangent to the Earth. At that distance the elevation of the satellite equals zero. Under Assumption~\ref{as:A1}, at least one satellite is visible at all times. Write $d_{ij}[z]$ for the distance in \eqref{eq:lawcos} evaluated at state $z$. The geometrically visible set is
\begin{equation}\label{eq:visibleset}
\mathcal V(z)=\{(i,j):d_{ij}[z]\leq d_{\rm hor}\}.
\end{equation}

\subsection{Probability Structure}

The initial state is uniform on the state torus $\Tst$ \cite[Ch.~4]{KH95}:
\begin{equation}
z_0 \sim \mathrm{Haar}(\Tst).
\end{equation}
Equivalently, choose the representative of $z_0$ in the half-open fundamental domain $[0,2\pi/N)\times[0,2\pi/M)$. Then $\theta_0$ and $\omega_0$ are independent and uniform on their intervals.
We denote its normalized Haar probability measure by
\begin{equation}\label{eq:haarmeasure}
\mu(\dd z)=\frac{NM}{(2\pi)^2}\dd z,
\qquad z\in\Tst.
\end{equation}
We consider no other orbital randomness. Let us define the speed ratio
\begin{equation}
\rho = {v_\theta}/{v_\omega}
\end{equation}
that determines the periodicity dichotomy in Section~\ref{sec:exact}.

\subsection{Association, Handover, and Performance Metrics}\label{sec:metrics}

Whenever the nearest satellite is unique, we denote its index by
\begin{equation}
a(t)=\arg\min_{i,j}d_{ij}(t).
\end{equation}
This physical index is defined on a labeled lift of the flow to the full torus. A lattice translation changes the lift and permutes the satellite indices. It does not change the serving-satellite distance or the times at which the physical serving satellite changes.
The handover epochs $\{T_k\}$ are the times at which $a(t)$ changes. The handover point process is $H=\sum_k\delta_{T_k}$. Its intensity $\lambda_H$ is the expected number of handovers per unit time. The sojourn time after the $k$th handover is $W_k=T_{k+1}-T_k$. At a stationary time, the residual sojourn time is $R=\inf\{t>0:a(t)\neq a(0)\}$. We use $W$ for a sojourn under the Palm probability $\Prob^0$ of $H$. This is the event-conditioned distribution observed immediately after a typical handover. We write $\E^0$ for its expectation.

Throughout the paper, the user latitude $\lat$ is a fixed model parameter. The dependence on $\lat$ enters every $d_{ij}(t)$ through $g$ in \eqref{eq:g}. It therefore propagates to $a(t)$, $H$, the sojourn quantities, and all communication metrics. We suppress this fixed dependence for notational simplicity. For example, $a(t)$ denotes $a(t;\lat)$.

We evaluate three handover-related temporal metrics and one effective-payload-rate metric.

\emph{1) Insufficient-preparation probability:} Suppose that preparation for the next handover begins when the current sojourn starts and requires $\tau_p$ seconds. The insufficient-preparation probability is
\begin{equation}\label{eq:metricprep}
p_{\mathrm{prep}}(\tau_p)=\Prob^0(W\leq\tau_p).
\end{equation}

\emph{2) Serving-link change probability:} Consider a scheduling or transmission decision made at a stationary time that requires the serving satellite to remain unchanged for $\tau_s$ seconds. Its serving-link change probability is
\begin{equation}\label{eq:metricchange}
p_{\mathrm{change}}(\tau_s)=\Prob(R\leq\tau_s).
\end{equation}

\emph{3) Service fraction:} Suppose that the first $\tau_h$ seconds after every handover are unavailable for payload transmission. The long-run service fraction is
\begin{equation}\label{eq:metricsvc}
\eta_{\mathrm{svc}}(\tau_h)
=\frac{\E^0[(W-\tau_h)^+]}{\E^0[W]}.
\end{equation}
Here $x^+=\max(x,0)$ denotes the positive part.

\emph{4) Effective payload rate:} We now couple the interruption model to the downlink rate. For a state $z$, let $a(z)$ be the nearest satellite on a labeled lift. The average received power from satellite $(i,j)$ is
\begin{equation}\label{eq:meanpower}
S_{ij}(z)=P_{\rm tx}G_{\rm ant}(d_{ij}[z])d_{ij}[z]^{-\alpha},
\end{equation}
where $P_{\rm tx}$ is the transmit power, $\alpha$ is the path-loss exponent, and $G_{\rm ant}(d)$ is the combined antenna gain.

Let $Z_{ij}$ denote independent and identically distributed nonnegative channel power gains with unit mean. They are independent of the orbital state. Under Nakagami-$m$ fading with $m\geq1/2$, the corresponding power gain satisfies $Z_{ij}\sim\operatorname{Gamma}(m,1/m)$. Thus, $\E[Z_{ij}]=1$ and its Laplace transform is $\mathcal L_Z(s)=(1+s/m)^{-m}$. The Rayleigh case is obtained at $m=1$. Moreover, $Z_{ij}$ converges to one as $m\to\infty$.

We assume a saturated shared-band downlink in which every visible satellite transmits. Therefore, every visible nonserving satellite contributes interference. Under the tie-set regularity condition in Assumption~\ref{as:A2}, the serving satellite is almost surely unique at a stationary time. Let $\sigma^2$ denote the noise power. The downlink signal-to-interference-plus-noise ratio (SINR) at state $z$ is
\begin{equation}\label{eq:sinr}
\Gamma(z,\boldsymbol Z)=
\frac{S_{a(z)}(z)Z_{a(z)}}
{\sigma^2+\sum_{(i,j)\in\mathcal V(z)\setminus\{a(z)\}}
S_{ij}(z)Z_{ij}}.
\end{equation}
The fading-averaged downlink rate over bandwidth $B$ is $r_{\rm dl}(z)=B\,\E_{\boldsymbol Z}[\log_2(1+\Gamma(z,\boldsymbol Z))\,|\,z]$.

To determine whether this rate contributes to payload transmission, let $\mathcal A(z)$ denote the elapsed time since the current serving association began. We refer to $\mathcal A(z)$ as the association age at state $z$:
\begin{equation}\label{eq:stateage}
\mathcal A(z)=\sup\{s\geq0:a(z-t'v)=a(z),\ 0\leq t'\leq s\}.
\end{equation}
The binary service indicator is $\chi_{\tau_h}(z)=\mathbf 1\{\mathcal A(z)>\tau_h\}$. It equals one precisely when the post-handover interruption interval has elapsed. The long-term fading-averaged effective payload rate from an initial state $z_0$ is
\begin{equation}\label{eq:effectiveratedef}
\overline{\mathcal R}_{\rm eff}(\tau_h;z_0)
=\lim_{T\to\infty}\frac{1}{T}\int_0^T
\chi_{\tau_h}(z(t))r_{\rm dl}(z(t))\dd t,
\end{equation}
whenever the limit exists. The service fraction $\eta_{\rm svc}$ measures only temporal availability. In contrast, the effective payload rate in \eqref{eq:effectiveratedef} weights each available state by its conditional downlink rate. If $r_{\rm dl}(z)$ is the constant $\mathcal R_0$, then $\overline{\mathcal R}_{\rm eff}=\mathcal R_0\eta_{\rm svc}$.
A lattice translation $z\mapsto z+h$ with $h\in\Lambda$ permutes the satellite indices without changing the unlabeled configuration. The serving index itself depends on the labeled lift. However, equality of serving indices along one lifted trajectory is preserved by a consistent permutation. The association age and service indicator are therefore $\Lambda$-periodic. Because the fading gains are independent and identically distributed across satellite labels, the conditional distribution of the SINR and the conditional rate $r_{\rm dl}(z)$ are also $\Lambda$-periodic. These performance quantities consequently descend to the state torus.

\begin{table}[t]
\centering
\footnotesize
\caption{Notation.}
\label{tab:notation}
\begin{tabular}{@{}l p{0.62\columnwidth}@{}}
\toprule
Symbol & Definition \\
\midrule
$r_e$, $r_s$ & radius of the Earth, radius of the orbits (altitude $= r_s - r_e$) \\
$u$, $\lat$ & position of the user, latitude of the user \\
$N$, $M$ & number of orbital planes, number of satellites per plane \\
$\varphi$ & inclination of the orbital planes \\
$\theta(t)$, $\omega(t)$ & node longitude of plane $0$ (Earth-fixed), common in-plane phase \\
$v_\theta$, $v_\omega$ & drift rate of the node longitude, orbital angular speed \\
$\rho$ & speed ratio $v_\theta/v_\omega$ \\
$x_{ij}(t)$, $d_{ij}(t)$ & position of satellite $(i,j)$, distance from the user to satellite $(i,j)$ \\
$g$ & central-angle cosine, see \eqref{eq:g} \\
$h_{ij}$, $\mathcal H_{N,M}$ & offset of satellite $(i,j)$, finite set of the $NM$ satellite offsets \\
$\Ttil$, $\Lambda$, $\Tst$ & full torus, symmetry lattice, state torus $\R^2/\Lambda$ \\
$z(t)$, $v$, $z_0$ & state $z_0 + tv \pmod{\Lambda}$, velocity $(-v_\theta,v_\omega)$, Haar initial state \\
$\Psi(t)$ & Walker point process $\Psi[z(t)]$ \\
$f$, $\Xs(t)$ & distance factor map and $\Xs = f(z(t))$, see \eqref{eq:Xstar} \\
$C_{ij}$, $C_0$ & serving cell of satellite $(i,j)$, serving cell of satellite $(0,0)$ \\
$\Sset$ & tie set (union of the serving-cell boundaries) \\
$a(t)$ & index of the serving satellite (argmin), defined off $\Sset$ \\
$\{T_k\}$, $H$ & handover epochs and the handover point process \\
$W_k$, $W$, $R$ & successive sojourn times, Palm sojourn time, stationary residual sojourn time \\
$\lambda_H$, $\Phi$ & handover intensity, inflow flux of one serving cell \\
$\Prob^0$, $\E^0$ & Palm probability and Palm expectation of $H$ \\
$\tau_p$, $\tau_s$, $\tau_h$ & preparation time, scheduling horizon, interruption time \\
$r_{\rm dl}(z)$ & conditional downlink rate at state $z$ \\
$\mathcal A(z)$, $\chi_{\tau_h}(z)$ & association age and post-interruption service indicator \\
$\overline{\mathcal R}_{\rm eff}$ & long-term handover-aware effective payload rate \\
$z^\star_1$, $z^\star_2$ & ascending and descending phase states at which a satellite is at the user zenith \\
$G$ & local metric converting phase displacements near zenith into squared central angles \\
$\delta$, $\hat\delta$ & offset $z^\star_2 - z^\star_1$ and its rescaled residue \\
$\kvec$ & integer part $E^{-1}\delta - \hat\delta$ of the rescaled offset \\
$E$, $\hat v$ & rescaling matrix $\mathrm{diag}(2\pi/N, 2\pi/M)$ and rescaled velocity $E^{-1}v$ \\
\bottomrule
\end{tabular}
\end{table}

\section{Main Results}\label{sec:results}

\subsection{Exact Handover Process}\label{sec:exact}

We characterize handover frequency and sojourn times through boundary crossings of the stationary Walker flow.

\subsubsection{Stationarity and ergodicity}

The factor map $f$ in \eqref{eq:Xstar} is continuous and Lipschitz because it is the minimum of finitely many smooth distance functions. Under Assumption~\ref{as:A1}, its range is contained in $[r_s-r_e,\sqrt{r_s^2-r_e^2}]$. We have the following result.

\begin{proposition}[Stationarity and ergodicity]\label{prop:stationarity}
The flow \eqref{eq:flow} is periodic if and only if $\rho\in\Q$. Under $z_0\sim\mathrm{Haar}(\Tst)$, the processes $\Psi$ and $\Xs$ are strictly stationary. Suppose that $\rho\notin\Q$. Then the flow is uniquely ergodic and both processes are ergodic. For every continuous map $F:\Tst\to\R$, we have
\begin{equation}\label{eq:birkhoff}
\frac{1}{T}\int_0^T F(z_0+tv)\dd t
\longrightarrow \int_{\Tst}F(z)\mu(\dd z),
\end{equation}
uniformly in $z_0$. Here, $\mu$ is the unique invariant measure in \eqref{eq:haarmeasure}. For $F\in L^1(\Tst,\mu)$, \eqref{eq:birkhoff} holds for $\mu$-almost every $z_0$ by the Birkhoff pointwise ergodic theorem.
\end{proposition}

\begin{IEEEproof}
The periodicity and unique-ergodicity dichotomy for the Walker flow was established in \cite{ChoTVT26}. Equation~\eqref{eq:birkhoff} is the Birkhoff average for an irrational linear flow. Unique ergodicity gives uniform convergence for continuous observables. The Birkhoff pointwise ergodic theorem gives $\mu$-almost-everywhere convergence for integrable observables \cite[Chs.~1--2]{Wal82}, \cite[Chs.~4--5]{KH95}, \cite{CFS82}. Stationarity follows because normalized Haar measure is invariant under the translation $z_0\mapsto z_0+\sigma v$. The two processes are measurable factors of this stationary flow. Measurable factors of an ergodic process are ergodic~\cite[Ch.~2]{Wal82}.
\end{IEEEproof}

Stationarity is temporal at the fixed latitude $\lat$. Unlike rotation-invariant Cox models \cite{ChoTCOM25,ChoTVT24,ChoJSAC24}, the Walker point process retains latitude dependence.

\subsubsection{Serving cells and handover epochs}

Each serving cell collects the full-torus states in which one satellite serves the fixed user.

\begin{definition}[Serving cells]\label{def:cells}
The serving cell of satellite $(i,j)$ is
\begin{equation}
C_{ij} = \{\, z \in \Ttil \;:\; d_{ij}[z] < d_{kl}[z] \ \ \forall (k,l) \ne (i,j) \,\},
\end{equation}
where $d_{ij}[z]$ denotes the distance \eqref{eq:lawcos} evaluated at the state $z$. Equivalently, $z \in C_{ij}$ exactly when the radial projection of the user onto $r_s\mathbb S^2$ lies in the Voronoi cell of $x_{ij}[z]$ in the spherical Voronoi tessellation generated by $\Psi[z]$ \cite[Ch.~9]{SKM13}.
\end{definition}

Equation~\eqref{eq:lawcos} is strictly decreasing in $g$. Therefore, the distance minimum and the $g$-maximum are attained by the same index set. It follows that
\[
C_{ij}=\{z:g(z+h_{ij})>g(z+h)\ \forall h\in\mathcal H_{N,M}\setminus\{h_{ij}\}\}.
\]
In particular, the cells do not depend separately on $r_s$ and $r_e$. The finite offset set in \eqref{eq:offsetset} is a finite group on the full torus. Its translations act transitively on the satellite labels. Therefore, $C_{ij}=C_{00}-h_{ij}$, and the $NM$ cells tile the full torus up to a null set. Each cell has area $|C_{00}|=(2\pi)^2/(NM)$. We write $C_0=C_{00}$.

\begin{definition}[Tie set]\label{def:tieset}
The \emph{tie set}, which is the union of the Voronoi cell boundaries in the state coordinates, is
\begin{equation}
\Sset = \Ttil \setminus \bigcup_{i,j} C_{ij}.
\end{equation}
Equivalently, $\Sset$ is the set of states at which the minimum in \eqref{eq:Xstar} is attained by at least two satellites.
\end{definition}

\begin{assumption}[Regularity of the tie set]\label{as:A2}
The parameters $(N,M,\lat,\varphi,v)$ are such that the tie set $\Sset$ is a finite union of analytic arcs. At each regular two-satellite tie, the gradient of the difference between the two serving-distance functions is nonzero. The velocity $v$ is transversal to $\Sset$ outside a finite set of tangency points. Triple ties, at which the minimum is attained by three or more satellites, form a finite set.
\end{assumption}

\begin{assumption}[Recurrence for a rational flow]\label{as:A3}
If $\rho\in\Q$, every orbit of the state flow crosses the tie set $\Sset$. No additional recurrence assumption is imposed when $\rho\notin\Q$.
\end{assumption}

\begin{figure}[t]
\centering
\includegraphics[width=1\columnwidth]{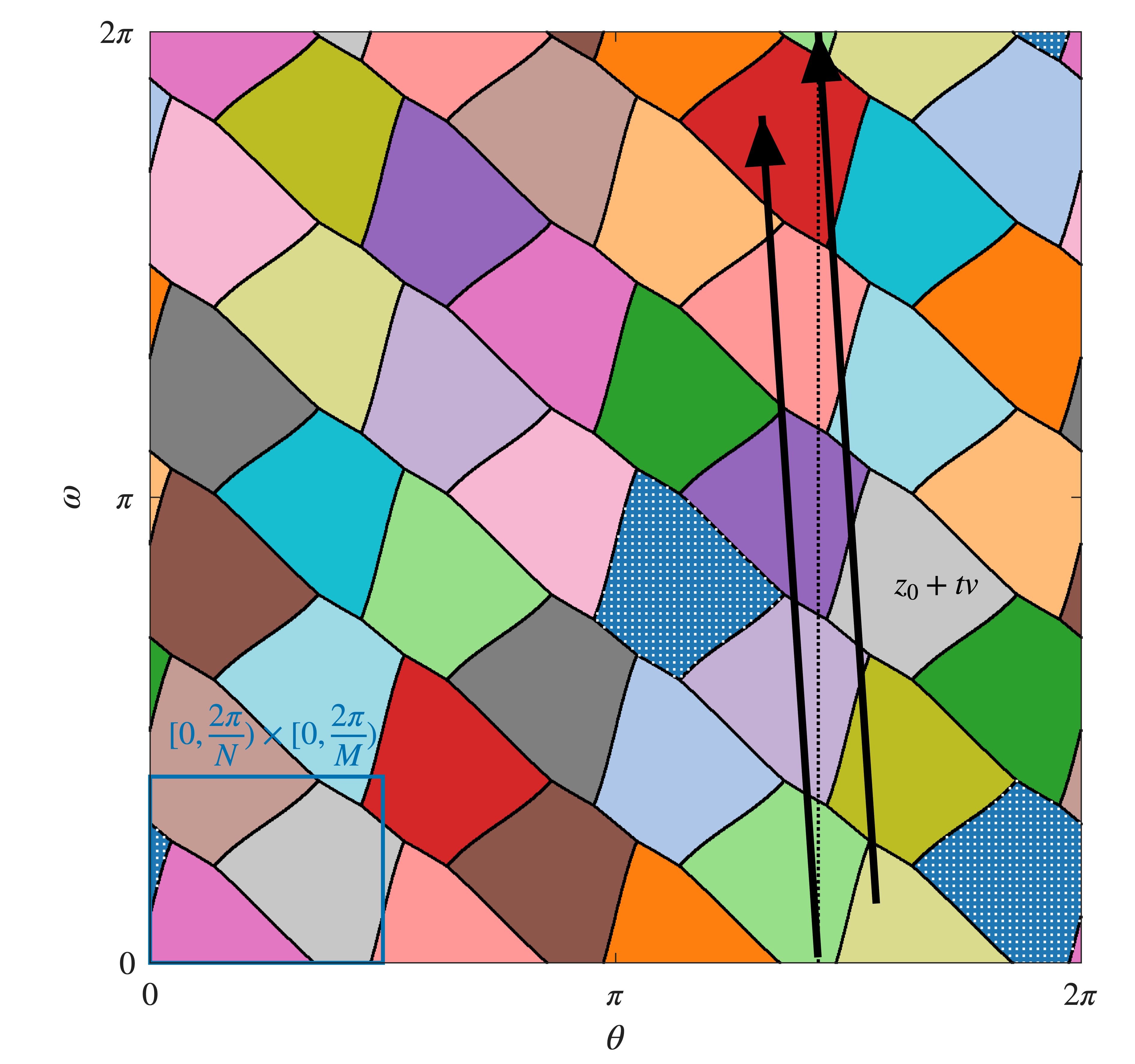}
\caption{Full-torus serving cells for $N=4$, $M=5$, and $(\lat,\varphi)=(25^\circ,53^\circ)$. The 20 cells are translates of $C_0$, each with ascending and descending components. White dots identify $C_0$. The black boundaries form $\Sset$. The thick line is a trajectory whose boundary crossings are handovers. The blue rectangle is a fundamental domain of $\Tst$.}
\label{fig:cellmap}
\end{figure}

The serving index is unique off $\Sset$. Proposition~\ref{prop:handover} identifies handovers with crossings of this set, as illustrated in Fig.~\ref{fig:cellmap}.

\begin{proposition}[Handover characterization]\label{prop:handover}
Let Assumptions~\ref{as:A1} and~\ref{as:A2} hold. For almost every initial state, the trajectory avoids the finitely many tangency and triple-tie states. Its crossing times of $\Sset$ form a discrete set $\{T_k\}$. Between consecutive crossings, $a(t)$ is constant. The process $\Xs$ is smooth and satisfies
\begin{equation}\label{eq:derivative}
\frac{\dd}{\dd t}\Xs(t) = -\frac{r_s r_e}{\Xs(t)}\, \big\langle \nabla g(z(t) + h_{a(t)}),\, v \big\rangle .
\end{equation}
At a crossing time $T_k$ with a handover from satellite $a$ to satellite $b$, the process $\Xs$ is continuous. Its one-sided derivatives satisfy
\begin{equation}\label{eq:jump}
\Xs'(T_k^+) - \Xs'(T_k^-) = -\frac{r_s r_e}{\Xs(T_k)}\,\big\langle \Delta_{ab},\, v \big\rangle < 0 ,
\end{equation}
where $\Delta_{ab} = \nabla g(z(T_k)+h_b) - \nabla g(z(T_k)+h_a)$. Hence, the derivative of $\Xs$ has only negative jumps. Each jump marks one handover.
\end{proposition}

\begin{IEEEproof}
Between crossings, $a(t)$ equals a fixed index and $h_a$ is constant. Differentiating \eqref{eq:lawcos} along the flow gives $2\Xs\Xs'=-2r_sr_e\langle\nabla g(z+h_a),v\rangle$. This identity is \eqref{eq:derivative}. At $T_k$, the two serving distances are equal. Therefore, $\Xs$ is continuous. The difference $g(z(t)+h_b)-g(z(t)+h_a)$ changes from negative to positive as the trajectory leaves the cell of $a$ and enters the cell of $b$. Transversality makes this crossing strict. Substituting the two serving indices into \eqref{eq:derivative} gives \eqref{eq:jump}.
\end{IEEEproof}

\subsubsection{Exact intensity and sojourn time}

Under the Haar initial state and Assumptions~\ref{as:A1}--\ref{as:A2}, $H$ inherits stationarity from the Walker flow. It is a simple point process with intensity $\lambda_H$ and the Palm quantities defined in Section~\ref{sec:metrics}.

\begin{theorem}[Flux and mean-sojourn formulas]\label{thm:flux}
Let Assumptions~\ref{as:A1} and~\ref{as:A2} hold. Then
\begin{equation}\label{eq:fluxformula}
\lambda_H = \frac{1}{(2\pi)^2}\int_{\Sset} \big|\langle v, n(\ell)\rangle\big| \dd\ell = \frac{\Phi}{|C_0|},
\end{equation}
\begin{equation}\label{eq:fluxdef}
\Phi = \int_{\partial C_0} \big|\langle v, n(\ell)\rangle\big|^{-} \dd\ell,
\end{equation}
where $n(\ell)$ is a unit normal of the tie set. On $\partial C_0$, it points outward from $C_0$. The notation $|\langle v,n\rangle|^{-}=|\langle v,n\rangle|\,\mathbf 1\{\langle v,n\rangle<0\}$ retains the inflow part of the boundary. The quantity $\Phi$ is the boundary length weighted by the inward normal speed. It measures the phase-space area entering the cell per unit time. If $\rho\notin\Q$, or if $\rho\in\Q$ and Assumption~\ref{as:A3} holds, then $\E^0[W] = 1/\lambda_H$.
\end{theorem}
\begin{IEEEproof}
The handover process is unchanged by translations in $\Lambda$. Its Haar average on the state torus therefore equals its uniform average on the full torus.

Proposition~\ref{prop:stationarity} shows that $H$ is stationary. Hence, $\lambda_H$ is the expected number of tie-set crossings per unit time. We evaluate this rate arc by arc. Fix an arc element of the tie set and thicken it in the normal direction. Each crossing of the arc produces one passage through the thickened set. The duration of that passage is inversely proportional to the normal speed $|\langle v,n(\ell)\rangle|$. Under the Haar initial state, the probability of lying in the thickened set equals its area fraction on the full torus. Fubini's theorem shows that the expected time spent in the set per unit time equals the same area fraction. This argument does not require equidistribution of an individual trajectory. It therefore applies to both rational and irrational $\rho$. Dividing this time fraction by the duration of one passage gives the crossing rate. The thickness cancels and leaves $|\langle v,n(\ell)\rangle|\dd\ell/(2\pi)^2$ \cite[Ch.~8]{SKM13}. Integration over the tie set gives the first equality in \eqref{eq:fluxformula}. Tangency points contribute zero because their normal speed vanishes. Assumption~\ref{as:A2} ensures that there are only finitely many such points.

The tie set consists of the $NM$ translates of $\partial C_0$ shared by neighboring cells. Each arc is the inflow boundary of exactly one of its two cells. Therefore, the total flux equals $NM\Phi$. Dividing by $(2\pi)^2=NM|C_0|$ gives the second equality.

It remains to compute the mean sojourn. For irrational $\rho$, every orbit is dense. It visits the interiors of multiple serving cells, and continuity forces it to cross their boundaries repeatedly. For rational $\rho$, Assumption~\ref{as:A3} supplies the same recurrence. The handover point process is therefore bi-infinite almost surely in either stated case. Palm inversion now gives $\E^0[W]=1/\lambda_H$ \cite[Sec.~4.2]{BB09}, \cite[Ch.~3]{DVJ03}.
\end{IEEEproof}

The intensity counts all handovers without distinguishing the orbital relation of successive serving satellites. For a handover from satellite $(i,j)$ to $(i',j')$ at state $z$, define the pass indicator $b_{ij}(z)=\operatorname{sgn}[\cos(\omega+2\pi j/M)]$. The values $+1$ and $-1$ denote ascending and descending motion, respectively, according to whether satellite latitude is increasing or decreasing. We partition the regular tie arcs into three orbit-aware classes. The class $\kappa=\mathrm{SP}$ has the same pass branch and the same orbital plane. The class $\kappa=\mathrm{DP}$ has the same pass branch and different orbital planes. The class $\kappa=\mathrm{AD}$ has different pass branches. This classification is hierarchical. We assign a handover between different pass branches to AD regardless of the plane indices. We divide the remaining same-branch handovers into SP and DP according to whether the orbital plane is preserved. Let $\Sset_\kappa$ denote the union of tie arcs in class $\kappa$. These class labels are the marks of the handover point process.

\begin{proposition}[Orbit-aware Palm mark distribution]\label{prop:marks}
Under the assumptions of Theorem~\ref{thm:flux}, the Palm probability that a typical handover belongs to class $\kappa$ is
\begin{equation}\label{eq:exactmark}
\Prob^0(\kappa)
=\frac{\displaystyle\int_{\Sset_\kappa}
|\langle v,n(\ell)\rangle|\dd\ell}
{\displaystyle\int_{\Sset}
|\langle v,n(\ell)\rangle|\dd\ell},
\qquad \kappa\in\{\mathrm{SP},\mathrm{DP},\mathrm{AD}\}.
\end{equation}
\end{proposition}

\begin{IEEEproof}
Apply the flux argument in Theorem~\ref{thm:flux} to $\Sset_\kappa$ and divide the resulting class-specific intensity by $\lambda_H$.
\end{IEEEproof}

The mean sojourn alone does not determine the time available for handover preparation. We therefore derive the sojourn-time distribution from serving-cell crossing times.

\begin{proposition}[Chord representation of the sojourn]\label{prop:chord}
Let Assumptions~\ref{as:A1} and~\ref{as:A2} hold. When $\rho\in\Q$, also let Assumption~\ref{as:A3} hold. For a boundary point $\ell\in\partial C_0$, let $\tau(\ell)=\inf\{t>0:\ \ell+tv\notin C_0\}$ denote the exit time of the flow started at $\ell$. Under $\Prob^0$, the sojourn time $W$ has the distribution of an exit time from $C_0$. Its starting point lies on the inflow boundary and follows the flux-normalized distribution. Thus,
\begin{equation}\label{eq:sojournexit}
\Prob^0(W>w)=\int_{\partial C_0}\mathbf 1\{\tau(\ell)>w\}\,\frac{\big|\langle v,n(\ell)\rangle\big|^{-}}{\Phi}\dd\ell.
\end{equation}
Under time-stationarity, the residual time satisfies
\begin{equation}\label{eq:residual}
\Prob(R>s)=\frac{1}{\E^0[W]}\int_s^\infty\Prob^0(W>w)\dd w,
\end{equation}
and it also satisfies
\begin{equation}\label{eq:covariogram}
\Prob(R > s) = \frac{1}{|C_0|}\Big|\{\, z \in C_0 \;:\; z + t v \in C_0 \ \ \forall t \in [0,s] \,\}\Big| .
\end{equation}
When a connected component of $C_0$ is convex, the right-hand side restricted to that component is the directional covariogram of the component in the direction $v$.
\end{proposition}

\begin{IEEEproof}
At a handover epoch, the state enters the new serving cell through its inflow boundary. Every cell is a translate $C_{ij}=C_0-h_{ij}$. Translation by $h_{ij}$ therefore maps the entry point to a point $Y\in\partial C_0$. The velocity is constant. Hence, this translation does not change the exit time. Between crossings, the state follows the straight flow. The next handover occurs when the flow started at $Y$ leaves $C_0$. Thus, $W=\tau(Y)$. The distribution of $W$ is therefore determined by the distribution of $Y$.

Under $\Prob^0$, the probability that $Y$ lies in an arc element $\dd\ell$ is proportional to the crossing rate of that element. The flux argument of Theorem~\ref{thm:flux} makes this rate proportional to $|\langle v,n(\ell)\rangle|^-\dd\ell$. Normalization over the inflow boundary gives the entry distribution $|\langle v,n(\ell)\rangle|^{-}\dd\ell/\Phi$. We then write $\Prob^0(W>w)=\E^0[\mathbf 1\{\tau(Y)>w\}]$. Integration under the entry distribution gives \eqref{eq:sojournexit}.

Equation~\eqref{eq:residual} is the Palm inversion formula \cite[Sec.~4.2]{BB09}, \cite[Ch.~3]{DVJ03}, written with the mean $\E^0[W]=1/\lambda_H$ of Theorem~\ref{thm:flux}.

For \eqref{eq:covariogram}, consider the uniform lift of a stationary state to the full torus. Conditional on the serving index, this state is uniform on the corresponding serving cell. Translation by $h_{ij}$ transfers this conditional distribution to the uniform distribution on $C_0$. The event $\{R>s\}$ occurs exactly when no handover takes place during the next $s$ seconds. Proposition~\ref{prop:handover} identifies this event with the absence of a tie-set crossing by $\{z+tv:t\in[0,s]\}$. The entire segment must therefore remain in $C_0$. The uniform distribution converts this condition into the normalized area in \eqref{eq:covariogram}. If a connected component of $C_0$ is convex, the segment remains in that component exactly when both endpoints belong to it. The corresponding set is the intersection of that component with its translate by $-sv$. Its area is the directional covariogram in the direction $v$.
\end{IEEEproof}

\subsection{Handover-Aware Effective Payload Rate}\label{sec:throughput}

Delivered rate depends on link quality during the time available for service. We therefore average the downlink rate only after the handover interruption has elapsed.

\begin{theorem}[Handover-aware effective payload rate]\label{thm:effectiverate}
Let Assumptions~\ref{as:A1}--\ref{as:A2} hold and fix $\tau_h\geq0$. Suppose that $\rho=v_\theta/v_\omega$ is irrational, $\sigma^2>0$, and $S_{a(z)}(z)>0$ for $\mu$-almost every $z$. Assume the state-independent fading model of Section~\ref{sec:metrics} and $r_{\rm dl}\in L^1(\Tst,\mu)$. Then, for $\mu$-almost every initial state $z_0$, the limit in \eqref{eq:effectiveratedef} exists and is given by
\begin{equation}\label{eq:effectiveratehaar}
\overline{\mathcal R}_{\rm eff}(\tau_h)
=\int_{\Tst}\chi_{\tau_h}(z)r_{\rm dl}(z)\,\mu(\dd z).
\end{equation}
Moreover,
\begin{align}
\eta_{\rm svc}(\tau_h)
&=\int_{\Tst}\chi_{\tau_h}(z)\,\mu(\dd z),\label{eq:etahaar}\\
\overline{\mathcal R}_{\rm eff}(\tau_h)
&=\eta_{\rm svc}(\tau_h)
\E_\mu[r_{\rm dl}(Z)\mid\chi_{\tau_h}(Z)=1].\label{eq:rateconditional}
\end{align}
Here $Z\sim\mu$, and the second identity holds for $\eta_{\rm svc}(\tau_h)>0$.
Thus $\overline{\mathcal R}_{\rm eff}$ generally differs from the product of $\eta_{\rm svc}$ and the ordinary ergodic rate $\overline{\mathcal R}_{\rm erg}=\int_{\Tst}r_{\rm dl}(z)\mu(\dd z)$. 

If the channel power gains are independent unit-mean exponential random variables, then
\begin{multline}\label{eq:rayleighrate}
r_{\rm dl}(z)=\frac{B}{\ln 2}\int_0^\infty
\frac{\exp[-t\sigma^2/S_{a(z)}(z)]}{1+t}\\
\times\prod_{(i,j)\in\mathcal V(z)\setminus\{a(z)\}}
\left(1+\frac{tS_{ij}(z)}{S_{a(z)}(z)}\right)^{-1}\dd t.
\end{multline}
\end{theorem}

\begin{IEEEproof}
For irrational $\rho$, Proposition~\ref{prop:stationarity} applies to the integrable observable $z\mapsto\chi_{\tau_h}(z)r_{\rm dl}(z)$. Its almost-everywhere statement gives \eqref{eq:effectiveratehaar}. We next apply the same result to $\chi_{\tau_h}$. The resulting integral is the long-run fraction of time for which the association age exceeds $\tau_h$. Palm inversion equates this fraction with $\lambda_H\E^0[(W-\tau_h)^+]$ \cite[Sec.~4.2]{BB09}. Definition~\eqref{eq:metricsvc} identifies this quantity with $\eta_{\rm svc}(\tau_h)$. This proves \eqref{eq:etahaar}. When $\eta_{\rm svc}(\tau_h)>0$, conditioning gives \eqref{eq:rateconditional}.

Under Rayleigh fading, define the aggregate interference as
\[
I(z)=\sum_{(i,j)\in\mathcal V(z)\setminus\{a(z)\}}S_{ij}(z)Z_{ij}.
\]
Conditional on $I(z)$, the exponential desired-link gain gives
\[
\Prob(\Gamma(z,\boldsymbol Z)>t\mid I(z),z)
=\exp\!\left[-\frac{t(\sigma^2+I(z))}{S_{a(z)}(z)}\right].
\]
Each independent interferer then contributes the Laplace factor $(1+tS_{ij}(z)/S_{a(z)}(z))^{-1}$. Averaging over the interference gives the product in \eqref{eq:rayleighrate}. Finally, we apply $\E[\log_2(1+\Gamma)]=(\ln2)^{-1}\int_0^\infty\Prob(\Gamma>t)(1+t)^{-1}\dd t$. The Walker-torus derivation of the corresponding typical-time rate is given in \cite{ChoTVT26}.
\end{IEEEproof}

\subsection{High-Density Analysis}\label{sec:geometry}

The exact formulas apply to finite constellations, but their serving-cell boundaries remain implicit. At high density, a local Voronoi approximation reveals how constellation size and orbital allocation affect handover intensity and service times. This approximation is not needed for Theorem~\ref{thm:effectiverate}.

\subsubsection{Limit tessellation and intensity}

At high density, the nearest satellite lies near the user zenith. It can approach the zenith on either an ascending or a descending pass. Candidates from these two passes determine the local serving geometry.

We first record the local geometry near the user zenith. Assume $0<\varphi<\pi/2$ and $|\lat|<\varphi$. The equation $s(z)=u/r_e$ has exactly two solutions $z^\star_1$ and $z^\star_2$. These are the ascending and descending zenith states. Appendix~\ref{app:limit} gives their expressions. Let $\rho_c(z)$ be the central angle between $s(z)$ and $u/r_e$. For a state displacement $w$ from either zenith state, $\rho_c(z^\star_k+w)^2=w^{\!\top}Gw+O(\lVert w\rVert^3)$. Here, $G$ is the Gram matrix in \eqref{eq:G}. It converts state displacements into angles on the sphere. Its determinant $\det G=\cos^2\lat-\cos^2\varphi$ is positive precisely under $|\lat|<\varphi$.

We now rescale to the natural cell scale. Define the rescaling matrix $E=\mathrm{diag}(2\pi/N,\,2\pi/M)$ and the coordinates $z=z^\star_1+E\zeta$. Then, the Gram matrix and the velocity become $\hat G=E^{\!\top}GE$ and $\hat v=E^{-1}v=(-\tfrac{N}{2\pi}v_\theta,\,\tfrac{M}{2\pi}v_\omega)$. 

Define the offset between the two zenith states and its rescaled residue as $\delta=z^\star_2-z^\star_1$ and $\hat\delta=E^{-1}\delta\ (\mathrm{mod}\ \Z^2)$. Equivalently, if $\delta=(\delta_\theta,\delta_\omega)$ and $\{x\}=x-\lfloor x\rfloor$ denotes the fractional part, then the residue is 
\begin{equation}\label{eq:deltacomponents}
\hat\delta(M,N)=
\left(\left\{\frac{N\delta_\theta}{2\pi}\right\},
      \left\{\frac{M\delta_\omega}{2\pi}\right\}\right).
\end{equation}
A point in the lattice lift of the finite offset set has the form $h\in\Lambda$ and has the rescaled coordinate $\hat h=E^{-1}h\in\Z^2$. Points that differ by the full-torus periods represent the same physical satellite label. Near its ascending pass, a satellite serves the user when $z+h$ is close to $z^\star_1$. Equivalently, $\zeta$ is close to $-\hat h$. Near its descending pass, $\zeta$ is close to $E^{-1}\delta-\hat h$. We write $\kvec = E^{-1}\delta-\hat\delta\in\Z^2$ for the integer part of $E^{-1}\delta$. For each pair $(M,N)$, we therefore introduce
\begin{equation}\label{eq:crystal}
L_{M,N} = \Z^2 \ \cup\ \big(\hat\delta(M,N) + \Z^2\big),
\end{equation}
a lattice with a design-dependent two-point basis. The point $-\hat h\in\Z^2$ carries the label (satellite $\hat h$, ascending). For $m\in\Z^2$, the point $\hat\delta+m$ carries the label (satellite $\kvec-m$, descending). Indeed, $\hat\delta+m=E^{-1}\delta-(\kvec-m)$.

For a limiting plane-to-slot ratio $\gamma>0$, set $Q_\gamma=\operatorname{diag}(\gamma^{-1},1)G\operatorname{diag}(\gamma^{-1},1)$. Let $\mathcal D_\gamma\subset\R^2/\Z^2$ be the set of residues $d$ for which $\Z^2\cup(d+\Z^2)$ has coincident generators or a $Q_\gamma$-ball whose interior contains no generator and whose boundary contains at least four distinct generators. These are the collision and Voronoi-vertex degeneracies. We use the usual quotient distance on $\R^2/\Z^2$ and state the approximation uniformly away from this set.

\begin{theorem}[Limit tessellation and intensity scaling]\label{thm:limit}
Fix $0<\varphi<\pi/2$, $|\lat|<\varphi$, $r_s>r_e$, and the velocity $v$ with $v_\omega>0$. Consider an integer sequence $(M,N)$ such that $M\to\infty$ and $N/M\to\gamma\in(0,\infty)$. Suppose that Assumptions~\ref{as:A1}--\ref{as:A2} hold along the sequence. Assume also that $\operatorname{dist}(\hat\delta(M,N),\mathcal D_\gamma)\geq c_0$ for a constant $c_0>0$. On every compact set in the $\zeta$ coordinates, the exact serving-cell boundaries are an $o(1)$ perturbation of the Voronoi boundaries of $L_{M,N}$ under $\|\zeta\|_{\hat G}=(\zeta^{\!\top}\hat G\zeta)^{1/2}$. The approximating cells are convex polygons. The two basis cells are congruent. Each basis cell has area $1/2$. Every approximating edge separates two different serving-satellite labels for all sufficiently large $M$. If $\mathfrak E_{M,N}$ is the set of these edges in one unit square, counted once, then
\begin{equation}\label{eq:limitintensity}
\lambda_H \;=\; \lVert\hat v\rVert \sum_{e \in \mathfrak{E}_{M,N}} \big|\pi_{\hat v^\perp}(e)\big|\,[1+o(1)] ,
\end{equation}
where $\pi_{\hat v^\perp}$ is orthogonal projection onto the line perpendicular to $\hat v$. Writing $K_{M,N}=\sum_{e\in\mathfrak E_{M,N}}|\pi_{\hat v^\perp}(e)|$ gives
\begin{equation}\label{eq:scaling}
\lambda_H = \frac{K_{M,N}}{2\pi}\sqrt{(M v_\omega)^2 + (N v_\theta)^2}\,[1+o(1)].
\end{equation}
\end{theorem}

\begin{IEEEproof}
See Appendix~\ref{app:limit}.
\end{IEEEproof}

Equation~\eqref{eq:scaling} separates orbital motion from serving-cell geometry. The square-root term grows linearly under joint densification. In contrast, the dimensionless geometric factor $K_{M,N}$ remains bounded under the stated conditions. It can nevertheless vary between successive integer designs. Thus, $K_{M,N}$ need not converge even when $N/M$ converges. If a subsequence satisfies $\hat\delta(M,N)\to\hat\delta_\infty\notin\mathcal D_\gamma$, its approximating tessellations converge to the fixed two-point-basis tessellation with residue $\hat\delta_\infty$.

For a specific finite constellation, we transform the $\hat G$-Voronoi diagram to Euclidean coordinates. We then enumerate its finite edge set and sum the transverse projections. Appendix~\ref{app:limit} gives the edge formula in \eqref{eq:Kedge}.

Equation~\eqref{eq:deltacomponents} explains the nonmonotone dependence on the integer design variables. Increasing $N$ by one advances the first component of $\hat\delta$ modulo one. Increasing $M$ by one advances the second component. These changes shift the two translated lattices in \eqref{eq:crystal} relative to each other. The shift changes which generators are neighbors and how their separating edges are oriented. It therefore changes the projected edge lengths that form $K_{M,N}$. The neighboring-cell structure can also change near a degenerate configuration. These geometric changes produce oscillations around the overall intensity growth. The modulation is periodic when the relevant phase increment is rational and quasiperiodic when it is irrational \cite{KN74}.

\subsubsection{Sojourn-Time Distribution}\label{sec:sojourncomp}

Fix a nondegenerate approximating tessellation in Theorem~\ref{thm:limit}. In Theorem~\ref{thm:sojourn}, Corollary~\ref{cor:service}, and their proofs only, $W$, $R$, $\lambda_H$, $\Prob^0$, and the service metrics refer to this approximating tessellation. The identities are exact for that tessellation and provide high-density approximations for the finite constellation. Write $K=K_{M,N}$ and fix one of its two congruent basis cells $P$. Let $e_\perp$ be a unit vector perpendicular to $\hat v$. Let $[\xi^-,\xi^+]$ be the projection of $P$ on $e_\perp$. Set $b_\perp=\xi^+-\xi^-$. For each transverse coordinate $\xi$, define $c(\xi)$ as the length of the chord through $P$ parallel to $\hat v$, divided by $\|\hat v\|$.

\begin{theorem}[Palm sojourn-time distribution]\label{thm:sojourn}
Assume that each extremal transverse coordinate $\xi^-$ and $\xi^+$ is attained at a vertex of $P$, rather than along an edge parallel to $\hat v$. Under $\Prob^0$,
\begin{equation}
W\overset{d}{=}c(\Xi),\qquad \Xi\sim\mathrm{Unif}[\xi^-,\xi^+].
\end{equation}
The function $c$ is concave and piecewise linear. Moreover,
\begin{equation}\label{eq:sojourncdf}
F_W(t) = 1 - \frac{\big|\{\xi : c(\xi) > t\}\big|}{b_\perp},
\end{equation}
is piecewise linear below $w_{\max}=\max c$ and has support $[0,w_{\max}]$. Its only possible atom is at $w_{\max}$. Moreover, $K=2\,b_\perp$ and $\lambda_H=2\lVert\hat v\rVert\,\big|\pi_{\hat v^\perp}(P)\big|$. Hence, the mean sojourn is $\E^0[W]=\int_0^\infty\big(1-F_W(t)\big)\dd t=1/\lambda_H$.
\end{theorem}

\begin{IEEEproof}
Flux through an inflow edge becomes $\|\hat v\|\dd\xi$. Therefore, the Palm entry coordinate in $P$ is uniform and the corresponding sojourn equals $c(\Xi)$. The reflection $\zeta\mapsto\hat\delta-\zeta$ maps one basis cell to the other and maps the flow direction to its reverse. It preserves every unoriented chord length. The two cell components therefore have the same Palm sojourn-time distribution.

Convexity of $P$ makes $c$ concave and piecewise linear. Hence, the superlevel-set length in \eqref{eq:sojourncdf} is piecewise linear in $t$. A constant segment of $c$ can occur only at its maximum, which gives the stated possible atom. The projections of the inflow and outflow boundaries each cover $[\xi^-,\xi^+]$ once. Their combined projection length is $2b_\perp$, so $K=2b_\perp$ and $\lambda_H=2\|\hat v\|b_\perp$. Finally, $\int_{\xi^-}^{\xi^+}\|\hat v\|c(\xi)\dd\xi=|P|=1/2$. This identity gives $\E^0[W]=1/\lambda_H$.
\end{IEEEproof}

\subsubsection{Service metrics}

We now translate the sojourn distributions into the three temporal metrics defined in Section~\ref{sec:metrics}.

\begin{corollary}[Residual sojourn and service metrics]\label{cor:service}
Under the assumptions of Theorem~\ref{thm:sojourn}, the residual sojourn time $R$ at a stationary time satisfies
\begin{equation}\label{eq:residualquad}
\Prob(R > s) = 2 \lVert \hat v \rVert \int_{\xi^-}^{\xi^+} \big(c(\xi) - s\big)^+ \dd\xi ,
\end{equation}
which is piecewise quadratic on $[0,w_{\max}]$. Three service metrics follow. The probability that a preparation procedure of duration $\tau_p$ does not complete within the typical sojourn is
\begin{equation}\label{eq:prepfail}
p_{\mathrm{prep}}(\tau_p)=\Prob^0(W\leq \tau_p)=F_W(\tau_p).
\end{equation}
The probability that the serving link changes within a scheduling horizon $\tau_s$ is
\begin{equation}\label{eq:horizonrisk}
p_{\mathrm{change}}(\tau_s)=\Prob(R\leq\tau_s)=1-\Prob(R>\tau_s).
\end{equation}
The fraction of time in service after the post-handover interruption $\tau_h$ is
\begin{equation}\label{eq:servicefraction}
\eta_{\mathrm{svc}}(\tau_h)
=\frac{\E^0[(W-\tau_h)^+]}{\E^0[W]}=\Prob(R>\tau_h).
\end{equation}
Consequently, $\overline{\mathcal R}_{\mathrm{eff}}=\mathcal R_0\,\eta_{\mathrm{svc}}(\tau_h)$ in the constant-rate specialization $r_{\rm dl}(z)=\mathcal R_0$.
\end{corollary}

\begin{IEEEproof}
At a stationary time, the state is uniform over the two congruent cell components. Consider flow-aligned coordinates. The part of a chord with more than $s$ seconds remaining has length $\|\hat v\|(c(\xi)-s)^+$. Integration over both components gives \eqref{eq:residualquad}. Equation~\eqref{eq:prepfail} restates the Palm sojourn-time distribution in \eqref{eq:sojourncdf}. Equation~\eqref{eq:horizonrisk} is the complement of \eqref{eq:residualquad}. For \eqref{eq:servicefraction}, a sojourn of duration $W$ leaves $(W-\tau_h)^+$ seconds for payload transmission. Palm inversion identifies the normalized mean $\E^0[(W-\tau_h)^+]/\E^0[W]$ with $\Prob(R>\tau_h)$ \cite[Sec.~4.2]{BB09}.
\end{IEEEproof}

\section{Numerical Results}\label{sec:numval}

We test the formulas using spherical-orbit Monte Carlo (MC) simulations. We then examine how orbital allocation affects service times, handover composition, and effective payload rate at comparable satellite populations. Finally, we consider two overlapping constellations.

The simulations propagate every satellite and record each serving-satellite change. Unless stated otherwise, we use $(\lat,\varphi)=(25^\circ,53^\circ)$ and an altitude of $550$ km. We set $B=10$ MHz, $P_{\rm tx}=20$ dBW, and $\alpha=2$. The combined antenna gain is $30$ dB within $946$ km and $0$ dB beyond that distance. The receiver temperature is $300$ K and the noise figure is $7$ dB. The default communication experiment uses independent Rayleigh fading. Every geometrically visible nonserving satellite transmits on the shared band and contributes interference.

For reproducibility, we evaluate the finite-constellation flux directly on $\partial C_0$. We refine each traced boundary point by enforcing equality of the two spherical distances. We then integrate $|\langle v,n\rangle|\dd\ell=|v_\omega\dd\theta+v_\theta\dd\omega|$ along the refined boundary. Integration over the full boundary gives $\lambda_H=(2|C_0|)^{-1}\int_{\partial C_0}|\langle v,n\rangle|\dd\ell$. We use 128 boundary points per plane or slot spacing and repeat representative designs at 192 points. For the sojourn-time calculation, we use 256 points and four-point Gauss--Legendre quadrature on every boundary segment. Each empirical sojourn-time distribution uses 16 independent trajectories of $480{,}000$ s with a sampling interval of $0.25$ s.

\begin{figure}[t]
\centering
\includegraphics[width=.95\columnwidth]{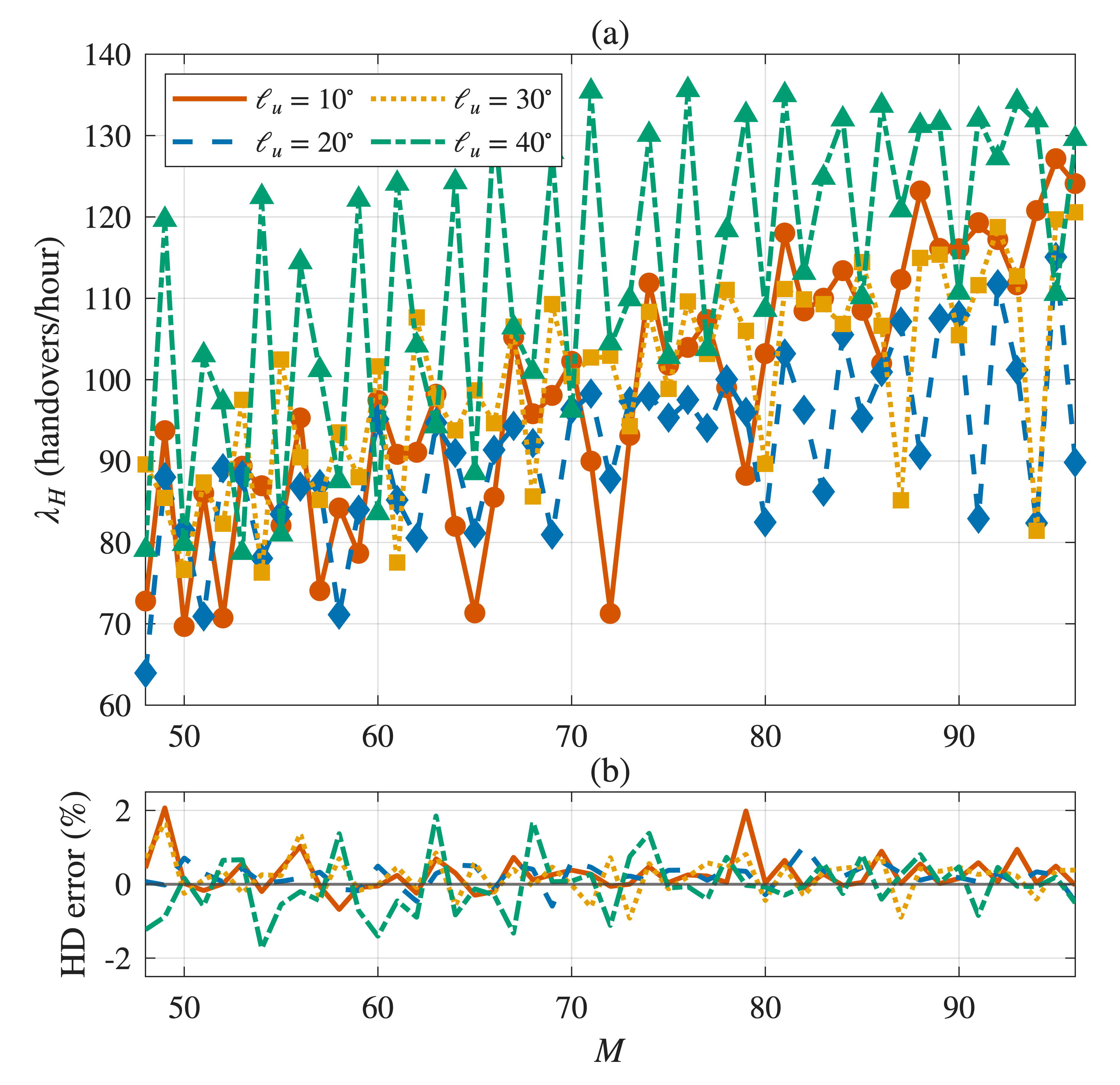}
\caption{Handover intensity versus $M$ for $N=72$ and four user latitudes. Panel (a) compares the exact finite-constellation boundary integral in \eqref{eq:fluxformula} with spherical-trajectory simulations at every integer $M$. Panel (b) shows $100(\lambda_H^{\rm HD}-\lambda_H^{\rm exact})/\lambda_H^{\rm exact}$ for the design-dependent high-density approximation in \eqref{eq:scaling}.}
\label{fig:lambdaH}
\end{figure}

\subsection{Handover Intensity}

In Fig.~\ref{fig:lambdaH}(a), the intensity grows with $M$ overall but oscillates between successive integer designs. Equation~\eqref{eq:scaling} captures both features. The exact and MC intensities differ by at most $0.58\%$. The high-density error in panel (b) stays within about $2\%$.

The oscillations follow from the relative placement in \eqref{eq:deltacomponents}, not simulation noise. Changing the integer design alters the projected edge lengths that form $K_{M,N}$. Latitude changes the location and amplitude of these oscillations. A smooth density trend alone would miss the differences between neighboring designs.

\begin{figure}[t]
\centering
\includegraphics[width=.95\columnwidth]{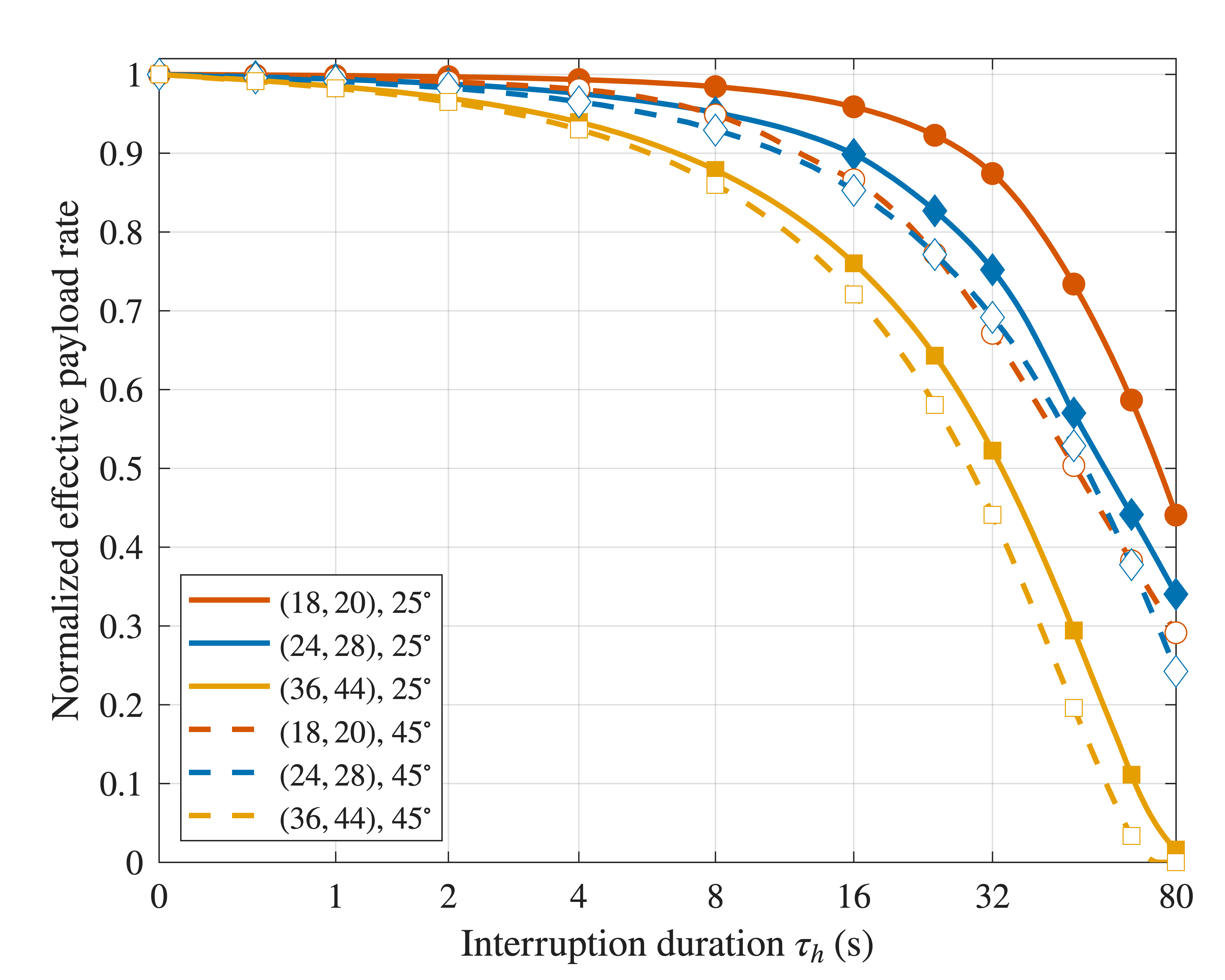}
\caption{Rayleigh effective-rate validation on a symmetric-logarithmic $\tau_h$ axis, normalized at $\tau_h=0$. Solid/filled and dashed/hollow series use $\lat=25^\circ$ and $45^\circ$, respectively. Lines evaluate \eqref{eq:effectiveratehaar} with \eqref{eq:rayleighrate}. Markers use trajectories with independently sampled fading. The deliberately exaggerated range up to $80$ s magnifies service loss as $\tau_h$ approaches the sojourn time. Practical interruptions are much shorter.}
\label{fig:effvalidation}
\end{figure}

\begin{figure}
\centering
\includegraphics[width=.95\columnwidth]{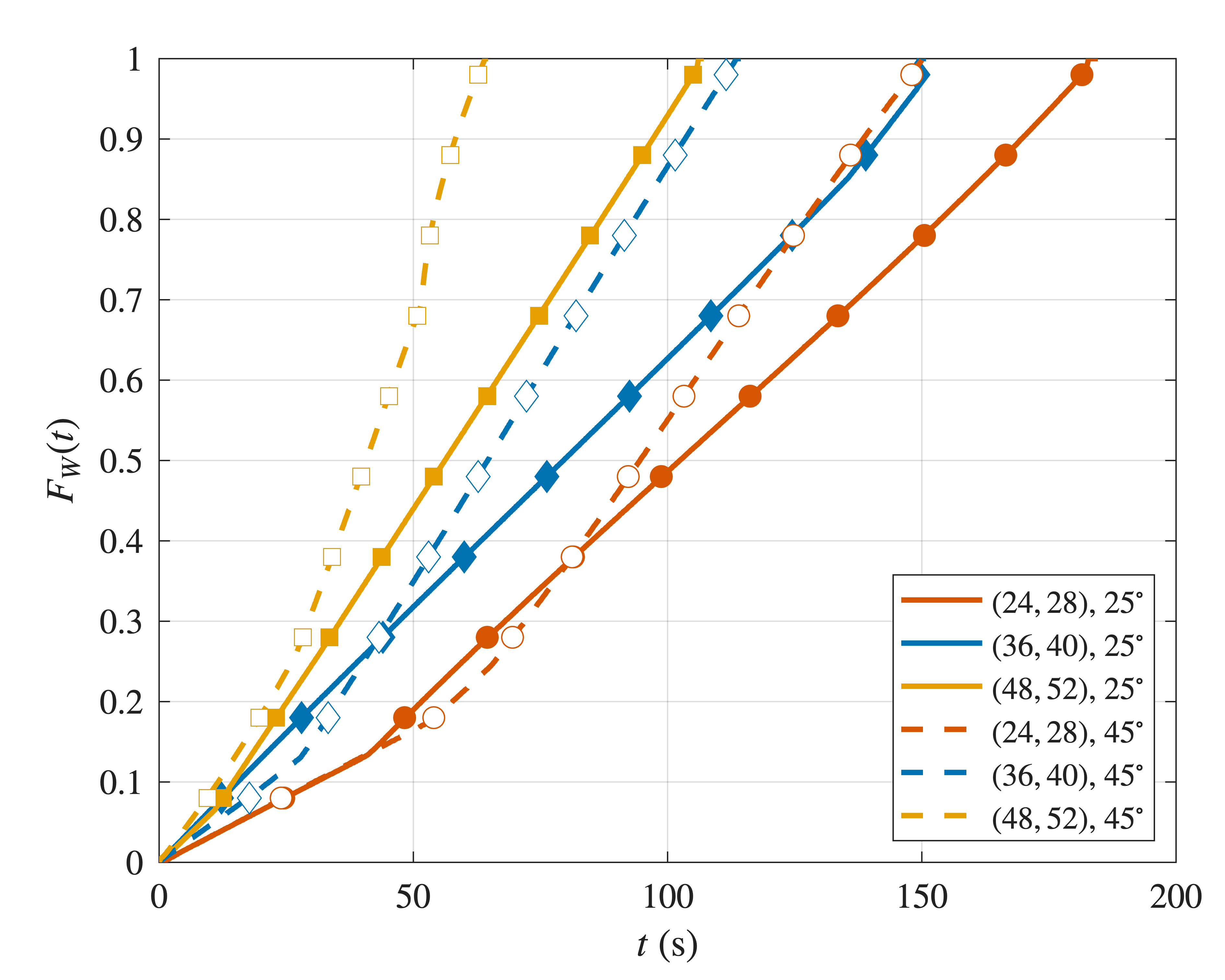}
\caption{Palm distribution function of the sojourn time for three constellations. Solid curves and filled markers use $\lat=25^\circ$. Dashed curves and hollow markers use $\lat=45^\circ$. Lines show direct finite-cell evaluations of \eqref{eq:sojournexit}. Markers show empirical distributions from spherical trajectories.}
\label{fig:sojourn}
\end{figure}

\begin{figure*}
\centering
\includegraphics[width=1\textwidth]{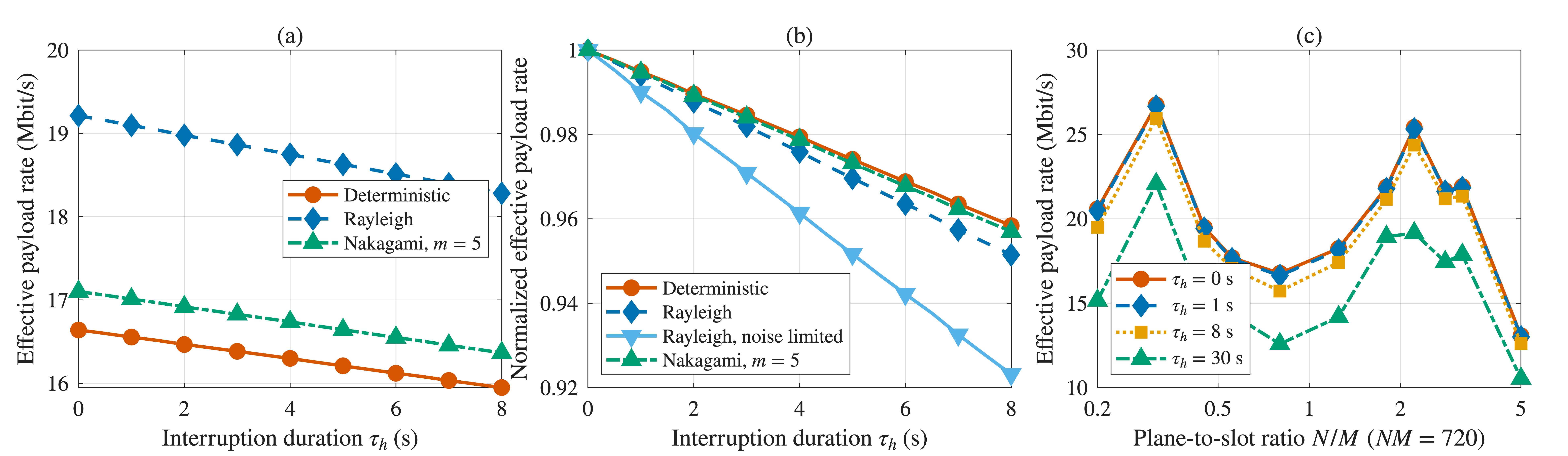}
\caption{Propagation sensitivity and fixed-satellite-budget design. Panel (a) shows the absolute effective payload rate for deterministic gains, Rayleigh fading, and Nakagami-$m$ fading with $m=5$ at $(N,M)=(24,28)$. Panel (b) normalizes each rate by its value at $\tau_h=0$ and includes a noise-limited reference. Panel (c) compares the integer allocations with $NM=720$ at $\tau_h\in\{0,1,8,30\}$ s.}
\label{fig:communication}
\end{figure*}

\subsection{Effective Payload Rate Validation}

Fig.~\ref{fig:effvalidation} shows how interruptions reduce the fraction of downlink rate delivered as payload. We compare $(N,M)=(18,20)$, $(24,28)$, and $(36,44)$ at $\lat=25^\circ$ and $45^\circ$. We normalize each curve by its rate at $\tau_h=0$. At $25^\circ$, the normalized rates for the three constellations are $0.984$, $0.952$, and $0.879$ at $\tau_h=8$ s, respectively. They decrease to $0.441$, $0.340$, and $0.016$ at $80$ s.

We use a uniform $241\times241$ state-torus grid and 80-point rate quadrature. Each MC curve averages six independent $240{,}000$-s trajectories sampled every $0.5$ s. Each sample uses independent unit-mean exponential gains for all visible links. The largest difference between the normalized analytical and MC rates is $6.51\times10^{-4}$.

The loss grows as $\tau_h$ approaches the sojourn time. The $(18,20)$ and $(24,28)$ curves at $45^\circ$ also cross. Their rate ordering therefore depends on the interruption duration. Equation~\eqref{eq:rateconditional} accounts for both service availability and the downlink rate during service. The service fraction alone does not retain this dependence.

\subsection{Palm Sojourn-Time Distributions}

Fig.~\ref{fig:sojourn} shows bounded sojourn times, unlike an exponential holding-time model. The upper limit is the longest uninterrupted flow segment inside a serving cell, measured in time. Densification shortens the sojourns. Integer design and latitude also affect the distributional shape. These distributions quantify the time available for handover preparation. The largest absolute difference between the analytical and empirical distribution functions is $0.023$.

\subsection{Propagation Sensitivity and Fixed-Budget Design}

Fig.~\ref{fig:communication}(a)--(b) compares deterministic gains, Rayleigh fading, and Nakagami-$m$ fading with $m=5$. We use \eqref{eq:rayleighrate} for Rayleigh fading and the Gamma Laplace transform defined in Section~\ref{sec:metrics} for Nakagami-$m$ fading.

Interference has a much larger effect on the absolute rate than the choice among the tested fading models. At $\tau_h=1$ s, the deterministic, Rayleigh, and Nakagami-$m$ rates are $16.55$, $19.10$, and $17.01$ Mbit/s. Their ordering is specific to the stated desired-link and interference model. The noise-limited Rayleigh rate is $189.19$ Mbit/s. We omit it from panel (a) to preserve the scale. The normalized losses in panel (b) also depend on propagation, consistently with \eqref{eq:rateconditional}.

Panel (c) shows why satellite number alone does not determine the delivered rate. We compare eleven allocations with $NM=720$ under Rayleigh fading. Without interruption, the rate ranges from $13.07$ to $26.75$ Mbit/s, a ratio of $2.046$. This variation comes from link and interference geometry alone. At $\tau_h=1$ s, the rates range from $13.01$ to $26.67$ Mbit/s. They retain $99.20\%$--$99.83\%$ of their uninterrupted values. At $30$ s, the retained fractions range from $73.61\%$ to $86.56\%$. Thus, plane-to-slot allocation controls both the baseline rate and the interruption penalty.

\begin{figure}
\centering
\includegraphics[width=.95\columnwidth]{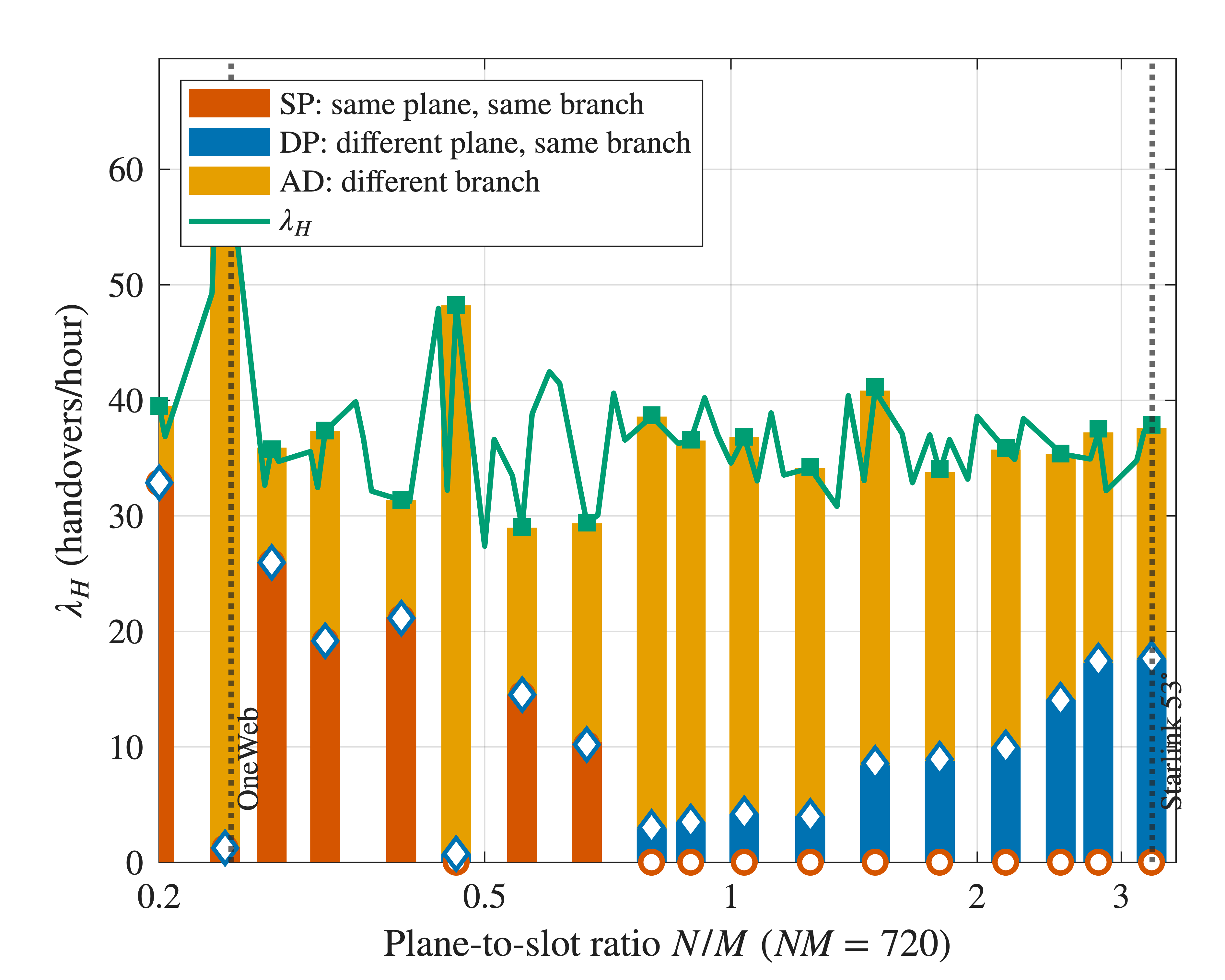}
\caption{Orbit-aware composition of the handover intensity for $NM=720\pm20$ at $\lat=25^\circ$. Each stacked bar shows direct marked boundary integrals for SP, DP, and AD. The line connects the total intensity over all tested pairs. Filled markers show empirical total handover intensities from spherical trajectories. Hollow markers show the two cumulative class intensities from the same trajectories. The dotted vertical lines mark the plane-to-slot ratios of OneWeb and the $53^\circ$ Starlink shell.}
\label{fig:classscaling}
\end{figure}

\subsection{Composition of the Handover Process}

Orbital allocation also changes the types of handovers. Fig.~\ref{fig:classscaling} applies Proposition~\ref{prop:marks} to designs within $20$ satellites of $NM=720$. We retain the SP, DP, and AD classes of Section~\ref{sec:exact}. In particular, AD does not require different orbital planes.

The SP share exceeds $0.8$ near $N/M=0.2$ and vanishes in the tested designs with $N/M\geq1$. Thus, allocation changes the orbital relation of successive serving satellites even at nearly the same satellite population. A model without orbital membership cannot recover these handover class probabilities.

\begin{figure}
\centering
\includegraphics[width=.95\columnwidth]{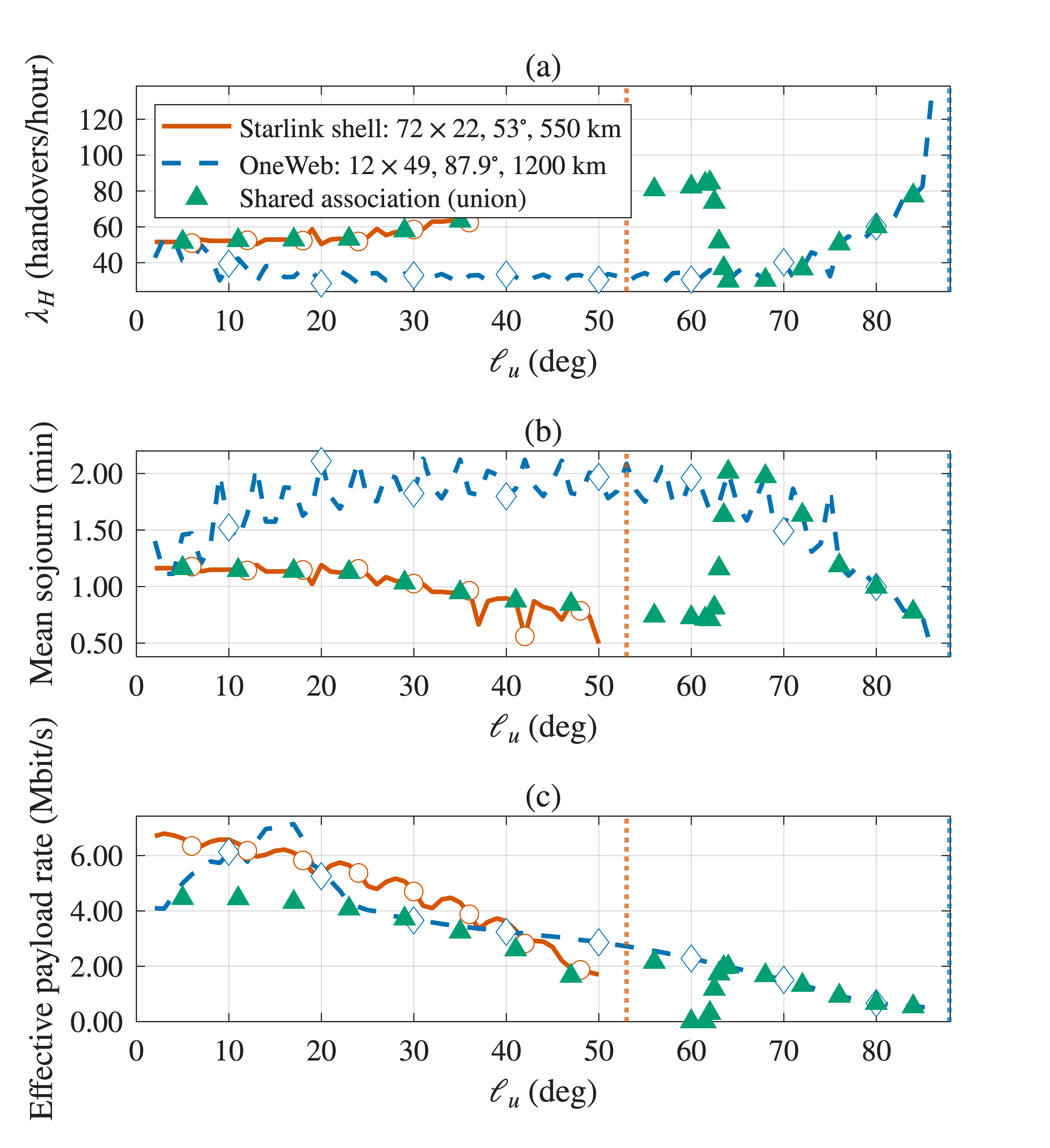}
\caption{Union of a $72\times22$ Starlink shell $(53^\circ,550~\mathrm{km})$ and a $12\times49$ OneWeb constellation $(87.9^\circ,1200~\mathrm{km})$ \cite{Pachler21}. Panels (a)--(c) show intensity, mean sojourn, and effective rate for $\tau_h=1$ s under Rayleigh fading and shared-band interference. Lines show single-constellation formulas within their latitude range. Hollow markers show each constellation alone. Filled markers show the union with independent uniform initial states, including five transition latitudes. Dotted lines mark inclinations, not visibility limits.}
\label{fig:multishell}
\end{figure}

\subsection{Infrastructure Sharing}

Fig.~\ref{fig:multishell} examines nearest-satellite association across two constellations with different altitudes and inclinations. We scale the main-lobe range with altitude. The single-constellation theorems do not cover their joint state. Nevertheless, where one constellation dominates and its latitude assumptions hold, its formulas closely predict intensity and mean sojourn.

Rate performance also depends on interference from the other constellation. At $23^\circ$, this interference reduces the rate from $5.7$ to $4.1$ Mbit/s. Near $60^\circ$, the lower constellation remains nearest but loses its main-lobe gain. The rate therefore drops before the dominant serving constellation changes.

We sample this association transition every $0.5^\circ$ from $61.5^\circ$ to $63.5^\circ$. At $62.5^\circ$, the two constellations account for $46.2\%$ and $53.8\%$ of serving time. Handovers between constellations account for $45.4\%$ of all handovers. A joint model is therefore needed to describe the handover process in this transition region.

\section{Conclusion}\label{sec:conclusion}

We analyze the handover process in a Walker constellation with zero inter-plane phasing. Under nearest-satellite association, each handover is a crossing of the nearest-satellite tie set. This representation yields exact finite-constellation flux formulas for the handover intensity and the Palm probabilities of the SP, DP, and AD classes. A chord representation gives the Palm sojourn-time distribution. The effective payload rate is a state-torus integral that preserves the dependence between serving-link quality and the elapsed time since the most recent handover. In the high-density regime, a design-dependent two-point-basis Voronoi tessellation gives the intensity scaling formula and approximations for the Palm and residual sojourn-time distributions.

The broader implication is that handover in a LEO network should not be treated only as a protocol problem after the constellation has been deployed.
Since orbital motion is planned, the resulting handover process can be anticipated at the constellation-design stage.
Our experiments show that networks with the same number of satellites can impose different control loads and deliver different effective payload rates when their satellites are distributed differently across orbital planes.
The two-constellation experiment extends this design perspective to overlapping networks.
Their combined performance depends on interactions through satellite selection and interference.
Joint assessment is therefore important when planning service across multiple constellations.
These observations motivate an extension of the exact framework to unions of Walker point processes.
Future work can also incorporate nonzero inter-plane phasing, moving users, and policy-dependent association to connect constellation design more directly to practical mobility management.

\appendices

\section{Proof of Theorem~\ref{thm:limit}}\label{app:limit}

Let $\epsilon=2\pi/M$. Because $N/M\to\gamma\in(0,\infty)$, the two lattice spacings $\epsilon$ and $\epsilon M/N$ have the same order. Constants below depend only on $\lat$, $\varphi$, $\gamma$, and $c_0$.

The zenith states solve $s(z)=u/r_e$. The third component of \eqref{eq:s} gives two in-plane phases. The first two components then give the node longitudes:
\begin{equation}\label{eq:zenith}
z^\star_k=(\theta_k,\omega_k),\quad
\omega_1=\arcsin\!\Big(\frac{\sin\lat}{\sin\varphi}\Big),\quad
\omega_2=\pi-\omega_1,
\end{equation}
where $\theta_k=\mathrm{atan2}(-\cos\varphi\sin\omega_k,\cos\omega_k)$ and $\omega_1\in[-\pi/2,\pi/2]$. At either solution, the Gram matrix is
\begin{equation}\label{eq:G}
G=(Ds)^{\!\top}(Ds)=
\begin{pmatrix}\cos^2\lat&\cos\varphi\\ \cos\varphi&1\end{pmatrix}.
\end{equation}
Here $Ds$ is the Jacobian of $s$. With $e_3=(0,0,1)$, we have $\partial_\theta s=e_3\times s$, $\|\partial_\omega s\|=1$, and $\langle\partial_\theta s,\partial_\omega s\rangle=\cos\varphi$. Taylor expansion gives
\begin{equation}\label{eq:localexpansion}
\rho_c(z_k^\star+w)^2=w^{\!\top}Gw+O(\lVert w\rVert^3).
\end{equation}

The matrix $G$ is positive definite under $|\lat|<\varphi$. Equation~\eqref{eq:localexpansion} and compactness therefore imply $c\|z-z_k^\star\|^2\leq\rho_c(z)^2\leq C\|z-z_k^\star\|^2$ near either zenith state. They also give a uniform cubic remainder. Away from both states, $\rho_c$ has a positive lower bound. The lattice lift contains a point within $C\epsilon$ of a zenith state. Hence, the minimum central angle is at most $C\epsilon$. Every minimizer must consequently lie within $C\epsilon$ of one of the two zenith states. In the rescaled coordinates, association therefore compares a uniformly bounded number of points of $L_{M,N}$ near $\zeta$.

For two relevant candidates $p\ne q$, divide their exact squared-central-angle difference by $\epsilon^2$. Smoothness of $s$ makes the rescaled remainder $O(\epsilon)$ in both value and first derivative on every bounded $\zeta$ window. The leading difference is
\begin{equation}\label{eq:apptie}
\lVert \zeta-p\rVert_{\hat G/\epsilon^2}^2
-\lVert \zeta-q\rVert_{\hat G/\epsilon^2}^2.
\end{equation}
This expression is affine in $\zeta$. Its zero set is the $\hat G$-bisector of $p$ and $q$. The normalized metric $\hat G/\epsilon^2$ converges to $Q_\gamma$. The separation from $\mathcal D_\gamma$ therefore bounds the relevant generator separations and vertex angles away from zero. The implicit function theorem makes every exact tie curve an $o(1)$ perturbation of its bisector in both position and tangent direction. Intersecting adjacent curves gives the same conclusion for the vertices.

We must also exclude an edge between generators with the same physical satellite label. On the same pass branch, distinct copies of one label differ by a nonzero vector in $N\Z\times M\Z$. Their separation diverges. On different branches, such copies differ by $E^{-1}\delta$ modulo $N\Z\times M\Z$. The smallest absolute second-coordinate difference is $M\operatorname{dist}(\delta_\omega,2\pi\Z)/(2\pi)$. This quantity has order $M$ because $|\lat|<\varphi$ is fixed. Relevant Voronoi neighbors remain at a uniformly bounded rescaled distance. Consequently, no edge can join two copies of the same satellite for sufficiently large $M$.

The reflection $\zeta\mapsto\hat\delta-\zeta$ exchanges the two basis cells. They are therefore congruent and each has area $1/2$. The eigenvalues of $\hat G/\epsilon^2$ stay between positive constants. Since the generators contain $\Z^2$, their Voronoi cells have a uniformly bounded diameter. A convex cell with area $1/2$ and bounded diameter has a positive lower bound on its width in every direction. The total transverse edge projection is twice this width. Thus, $K_{M,N}$ is bounded above and away from zero.

Away from the vertices, the tie curves and their tangent directions converge uniformly to the polygonal boundaries. Vertex neighborhoods have vanishing total length. The exact flux consequently differs from the polygonal flux by $o(\|\hat v\|)$. The positive lower bound on $K_{M,N}$ makes this a relative $o(1)$ error. In the rescaled coordinates, an edge contributes $\|\hat v\|$ times its transverse projection. Summation gives \eqref{eq:limitintensity}. The identity $\hat v=E^{-1}v$ then gives \eqref{eq:scaling}. For an edge with endpoints $\zeta_1$ and $\zeta_2$, the required projection is
\begin{equation}\label{eq:Kedge}
\big|\pi_{\hat v^\perp}(e)\big| = \frac{\big| \hat v_1 (\zeta_{2} - \zeta_{1})_2 - \hat v_2 (\zeta_{2} - \zeta_{1})_1 \big|}{\lVert \hat v \rVert}.
\end{equation}

\end{document}